\documentclass[11pt]{article}

\usepackage[T1]{fontenc}
\usepackage[utf8]{inputenc}
\usepackage[margin=1in]{geometry}
\usepackage{graphicx}
\usepackage{amsmath,amssymb,booktabs}
\usepackage[authoryear,round]{natbib}
\usepackage{xcolor}
\IfFileExists{xurl.sty}{\usepackage{xurl}}{\usepackage{url}}
\usepackage[hidelinks]{hyperref}
\usepackage{microtype}

\title{Positive-only geospatial discovery through conditional generative modeling of mineral occurrences and geological structures}
\author{
Bas Peters\textsuperscript{1,*}, Eldad Haber\textsuperscript{2}, Moshe Eliasof\textsuperscript{3},\\
George Turkiyyah\textsuperscript{4}, David Keyes\textsuperscript{4}\\[0.7em]
\small\textsuperscript{1}Earth Dynamics AI, Vancouver, BC, Canada\\
\small\textsuperscript{2}Department of Earth, Ocean, and Atmospheric Sciences,\\
\small The University of British Columbia, Vancouver, BC, Canada\\
\small\textsuperscript{3}Department of Applied Mathematics and Theoretical Physics,\\
\small University of Cambridge, Cambridge, UK\\
\small\textsuperscript{4}Applied Mathematics and Computational Science,\\
\small KAUST, Thuwal, Mekkah, Saudi Arabia\\[0.5em]
\small\textsuperscript{*}Corresponding author: \href{mailto:bas@earthdynamics.ai}{bas@earthdynamics.ai}
}
\date{}

\begin{document}
\maketitle

\begin{abstract}
The discovery of critical earth resources and the accurate mapping of the planet's tectonic and structural boundaries present major challenges for modern earth science. Both tasks have sparse positive observations but lack reliable negative labels. Mineral deposits and crustal boundaries are observed as sparse locations, whereas unmapped regions cannot be reliably treated as negative samples. Furthermore, similar geophysical surface signatures arise from different plausible subsurface geological states, creating an inherently ambiguous inverse problem. Traditional data-driven prospectivity methods typically rely on deterministic pixel-wise score maps and pseudo-negative sampling, which can introduce systematic spatial biases and collapse subsurface ambiguity into a single prediction. In this paper, we employ a form of flow matching that is tailored to geospatial problems and investigate its application and extensions to continental-scale mineral and structural discovery. Rather than classifying pixels, we learn a conditional spatial distribution over positive occurrence locations given multi-modal geo-images, and without requiring negative samples. The learned continuous transport field driven by an image-guided velocity network, relates dense geophysical rasters to sparse point labels. We examine mineral occurrences and geological structure completion. Furthermore, we examine the implicit spatial prior induced by tile-based sampling, consider spatial weighting, and develop a multiscale flow with a shared scale-conditioned velocity network and hierarchical coarse-to-fine particle allocation. In spatially disjoint validation blocks, our approach generates enrichment factors above random spatial selection across multiple kernel-density bandwidths.
\end{abstract}

\noindent\textbf{Keywords:} Conditional Flow Matching; Mineral exploration; Positive-only learning; Spatial density estimation; Structural geology; Multiscale modeling.

\section{Introduction}
Mineral exploration and structural geological mapping are tasks in which observations are incomplete and decisions can be costly. Demand for minerals such as copper, gold, lithium, and cobalt motivates continued exploration, yet economically viable mineralization is spatially rare, geologically complex, and only indirectly observed through noisy, heterogeneous measurements. In practice, modern exploration workflows attempt to fuse geological, geophysical, and geochemical observations to create mineral prospectivity maps that rank potential targets for drilling \citep{BonhamCarter1994,Carranza2009,Zuo2020}. Despite improvements in survey coverage and data processing, the global discovery rate of significant mineral deposits has declined over the past decade \citep{Schodde2025}. Meanwhile, physical drilling remains costly and uncertain \citep{SingerKouda1999}.

Machine learning methods, with their ability to identify patterns in multimodal data, are natural candidates to consider for tackling these problems. However, an obstacle to supervised learning in mineral exploration and structural mapping is the positive-only (PO) nature of the labels \citep{ElkanN08,BekkerDavis2020Survey,kiryo2017nonnegative}. We observe a limited set of labeled positives---such as known historical mines, surface outcroppings, or mapped fault lines---but we do not observe trustworthy negatives. An unlabeled location on a map may be untested, undiscovered, buried under deep sedimentary cover, or simply uneconomic under current market conditions; it is not a definitive proof of absence.

A common, yet flawed, workaround in data-driven prospectivity mapping is to sample pseudo-negatives from these unlabeled regions to train standard binary regressors or classifiers (e.g., Random Forests, Logistic Regression, or semantic segmentation networks) \citep{Carranza2008,Cracknell01122015,GranekHaber2015SDM,granek2016application,McMillanTLE}. However, this introduces systematic errors due to sampling unknown positives as negative labels \citep{ZuoWang2020}. Historical exploration is not random; it is spatially concentrated near existing infrastructure, historic mining activity, and accessible terrain \citep{hronsky2019applying}. Treating unexplored, remote regions as ``negatives'' can reinforce historical sampling bias and discourage predictions in underexplored regions.

Beyond the lack of negative samples, these problems also involve epistemic uncertainty: uncertainty that arises from a lack of complete knowledge of the physical system. The same surface and near-surface measurements (e.g., magnetics, gravity, geochemical assays) can be mathematically and physically consistent with different plausible subsurface states. The inverse problem of deducing the subsurface from surface observations is inherently ill-posed and one-to-many.

A positive-only generative formulation provides an alternative to predicting a single discriminative score at each location. Geospatial Conditional Flow Matching (GeoCFM) was recently introduced for positive-only, local mineral occurrence sampling \citep{EliasofHaber2026GeoCFM}. Here, we build on that framework to study local-to-continental-scale applications and extensions. Extending predictions from individual tiles to regional maps requires specifying how samples are allocated across tiles; this motivates the spatial-prior analysis and multiscale approach developed below. Rather than classifying individual pixels as ``deposit'' or ``barren'', GeoCFM learns a conditional spatial density over continuous point coordinates. By drawing samples from this learned density, GeoCFM avoids explicit negative sampling and produces spatial hypotheses reflecting the fitted conditional distribution, while remaining subject to uncertainty in the observed labels and geological information. We first assess mineral occurrences and mapped crustal boundaries in Australia, then investigate spatial weighting and multiscale sampling using U.S. mineral-occurrence data.

\begin{figure}
    \centering
    \includegraphics[width=1\linewidth]{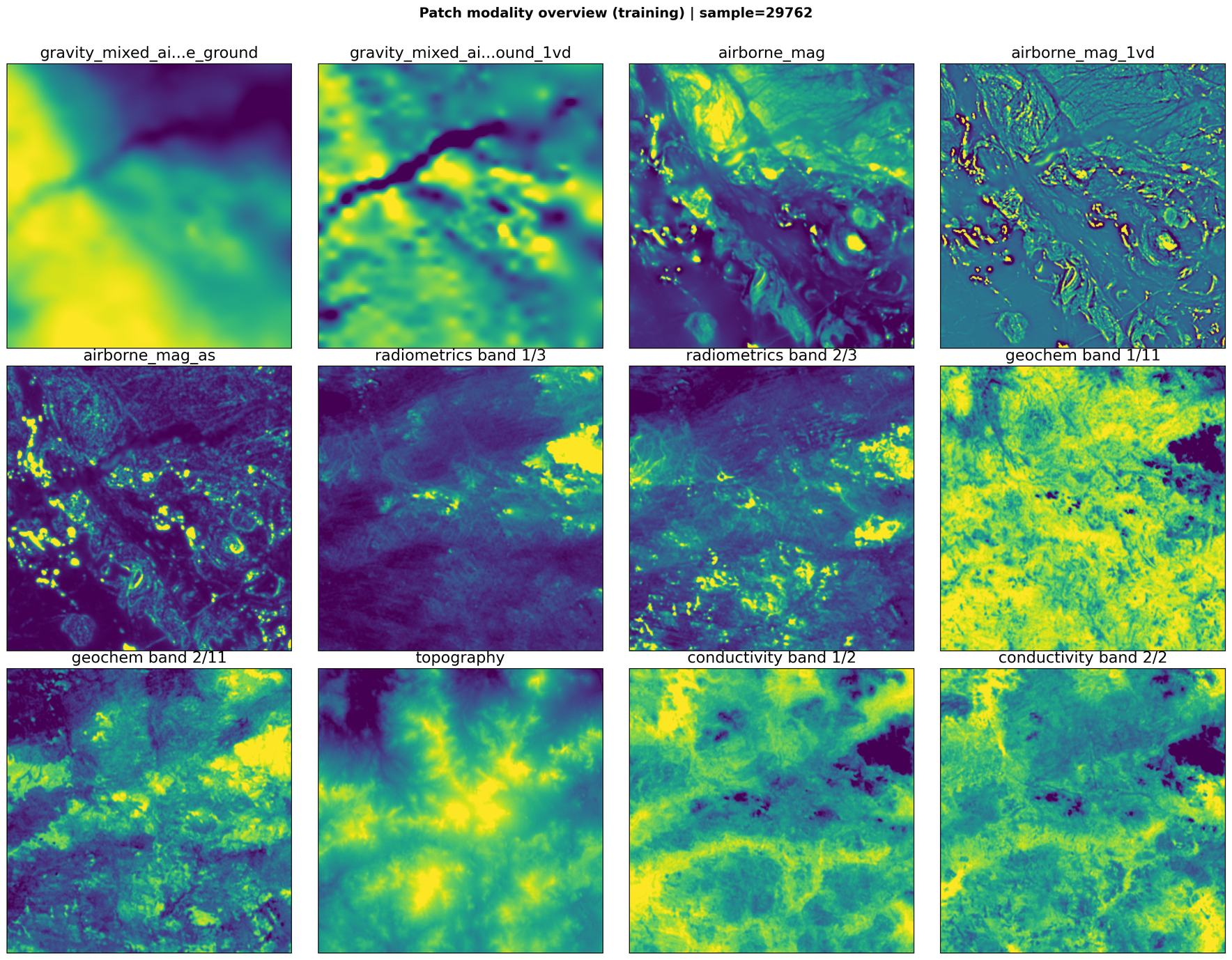}
    \caption{One $96 \times 96\,\mathrm{km}$ patch of data, showing a subset of the $22$ data modalities used for training and inference ($5$ geophysical, $3$ radiometric, $11$ geochemical, one topographic, and $2$ conductivity layers derived from inversion). The conditioning dataset covers all of Australia.}
    \label{fig:data_modalities}
\end{figure}

\section{Related Work}
Mineral discovery, also known as prospectivity mapping, is a well-established field (see the reviews \citep{sun2024review, hronsky2019applying,Zuo2020}). Early approaches used weights of evidence and related linear models \citep{porwal2010weights, zhang2015mineral}, while later work adopted support vector machines, random forests, logistic regression \citep{granek2016application, zuo2011support}. Neural networks were explored early \citep{brown2000artificial}, and recent deep-learning methods have been used to integrate heterogeneous geoscience data \citep{xiong2018mapping, granek2016application, xu2021mineral}. However, uncertainty remains difficult to represent in prospectivity mapping, especially when reliable negative labels are unavailable \citep{zuo2021uncertainties, hronsky2019applying}.

Positive-unlabeled (PU) learning trains models from labeled positives and an unlabeled population that may contain both positives and negatives. Existing PU methods \citep{lee2003weighted, liu2003building, ElkanN08, mordelet2014bagging, duplessis2015convex, kiryo2017nonnegative} often require assumptions about class priors or the labeling mechanism, such as selected-completely-at-random sampling \citep{BekkerDavis2020Survey, bekker2020beyondScar}, which are difficult to justify or verify in geoscience. Related one-class and novelty-detection methods estimate the support of the target class \citep{scholkopf2001support, tax2004support, ruff2018deep}, but they typically produce support boundaries or anomaly scores rather than conditional spatial densities over plausible occurrence locations.

Statistical methods have addressed presence-only spatial modeling, including species-distribution models, MaxEnt, presence-background methods, and spatial point-process models \citep{phillips2006maxent, elith2011maxent, renner2013equivalence, fithian2013finite, baddeley2015spatial}. This literature emphasizes that background samples are not true negatives and that biased sampling effort can cause models to reproduce observation patterns rather than the target process \citep{phillips2009sample, ward2009presence}. Similar issues arise in remote sensing and mineral prospectivity mapping, motivating the use of PU and one-class methods \citep{li2011pulRemote, li2021oneClassRemote,xiong2021pulMineral, zhang2022bpulBcslr, farahbakhsh2023ganPul, jacksonConstrained}, while randomly sampled pseudo-negatives can substantially affect predicted prospectivity patterns \citep{ZuoWang2020}.

Methodologically, GeoCFM is related to recent generative transport models. Normalizing flows and score-based generative models provide flexible tools for learning complex probability distributions \citep{papamakarios2021normalizing, vahdat2021score}. Flow matching learns continuous-time transport fields with simulation-free training objectives \citep{albergo2023interpolants, Lipman2023FlowMatching}. For mineral prospectivity, \citet{EliasofHaber2026GeoCFM} adapted these ideas to positive-only point targets, introducing GeoCFM with continuous-coordinate transport conditioned on multimodal geoscience rasters. Their study included synthetic examples, USGS Earth MRI data, and comparisons against basic methods for density estimation and supervised learning with pseudo-negatives. The present work applies this formulation to Australian mineral and structural data. It then examines how independent tile-level predictions are combined at continental scale, including the effects of equal particle allocation, explicit spatial weighting, and a multiscale alternative.

\section{From Positive-Only Labels to Conditional Spatial Density Estimation}

In standard supervised segmentation or classification, the model is trained to distinguish positive pixels from negative pixels. In positive-only geoscientific discovery, however, the unlabeled domain is a mixture of true negatives and unobserved positives. Unlabeled regions may include both absent and as-yet-unobserved occurrences. Assigning binary negative labels to this domain therefore imposes assumptions about the observation process that are generally unavailable.

GeoCFM instead treats the observed positive coordinates as samples from an empirical conditional spatial distribution. Given a multimodal geoscientific data cube, the goal is not to estimate a calibrated probability that each pixel is truly positive or negative, but to learn a density over plausible positive occurrence locations. High-density regions are therefore interpreted as areas of stronger support under the fitted model and as candidate locations for further investigation. In contrast, low-density regions should not be interpreted as confirmed negatives.

This distinction determines how the fitted density should be interpreted. A pseudo-negative classifier learns a discriminative score that depends on how unlabeled pixels were sampled and labeled during training. GeoCFM learns a conditional generative model for positive coordinates without assigning negative labels to unlabeled space. The following section formalizes this density-based view by introducing latent geological uncertainty and the marginalized occurrence distribution that GeoCFM seeks to approximate.

\section{Geospatial Targeting, Epistemic Uncertainty, and Implicit Marginalization of Latent Geology}

To formalize the problem of mineral and structural discovery, we distinguish observed data from unobserved geological variables. Mineralization and tectonic structuring depend on both observed geoscientific measurements and latent, unobservable geology and geochemistry.

Let $d \in \mathbb{R}^{C \times H \times W}$ denote the observable multi-channel geo-images (e.g., rasterized images of magnetics, gravity, topography, radiometrics, geochemistry, conductivity). See Figure~\ref{fig:data_modalities} for an example. Let $g \in \mathcal{G}$ represent the true geological context---unobserved geological properties such as deep lithological structures, fluid pathways, and tectonic history.

Because $g$ is not directly observed and is only weakly constrained by surface measurements $d$, inferring the location of occurrences $p$ from $d$ alone is fundamentally ill-posed. Multiple configurations of the latent variable $g$ can yield visually indistinguishable surface observations $d$, yet only a subset of those configurations will actually host economic mineralization or major crustal faults.

Therefore, we must treat $g$ as a nuisance variable and formulate mineral discovery probabilistically by marginalizing the latent geology. We represent occurrences not as a dense binary mask, but as a set of continuous spatial coordinates $p \in \mathbb{R}^2$ within the geographic domain. Following the conceptual latent-geology formulation in \citet{EliasofHaber2026GeoCFM}, a generative description can be written hierarchically as
\begin{equation}
g \sim \pi(g), \quad d|g \sim \pi(d|g), \quad p|d,g \sim \pi(p|d,g).
\end{equation}
In this formulation:
$\pi(g)$ is the prior over the \textbf{latent Earth state}. It represents the full current, historical, and temporal physical state. $\pi(d|g)$ is the \textbf{forward observation model}. It describes how the deep state $g$ manifests as surface-detectable signatures $d$. Because its inverse mapping is often non-unique (the ``one-to-many'' problem), a single $d$ is consistent with multiple plausible $g$ states. $\pi(p|d,g)$ is the \textbf{conditional occurrence density}. It represents the probability that a specific location hosts a deposit or structure, given both the observable data and the underlying geological context.

After observing the geo-image or the data cube $d$, the prior uncertainty over the geological states is updated to the posterior distribution
\begin{equation}
    \pi(g|d)
    =
    \frac{\pi(d|g)\pi(g)}{\pi(d)}.
\end{equation}
This posterior represents the distribution of latent geological states that are consistent with the observed data. In practice, this distribution is not explicitly available: the true prior over geological states, the forward observation model, and the normalizing evidence $\pi(d)$ are all unknown or intractable. Nevertheless, it provides a useful conceptual object for describing the uncertainty that remains after conditioning on the available observations.

The specific occurrence density of interest for mineral exploration should be conditioned only on the observed data, and is therefore the marginal distribution obtained by integrating out the hidden latent-earth states
\begin{equation}
\pi(p|d) = \int \pi(p|d,g)\pi(g|d)dg.
\end{equation}
This expression is not intended as a directly computable integral. Rather, it serves as the probabilistic motivation for our work, and formalizes the fact that the occurrence density $\pi(p|d)$ must account for all geological states that remain plausible after observing $d$. Since neither $\pi(g| d)$ nor $\pi(p|d,g)$ is available explicitly, GeoCFM avoids explicit inference over $g$ and instead learns to sample directly from the marginalized conditional distribution $\pi(p|d)$ from observed pairs of geo-images and positive occurrence locations. The training points represent the observed positive-label process rather than the complete, unobserved geological occurrence process. We therefore interpret the learned density as a model of plausible observed or discoverable positives under the available data, unless additional assumptions are made about the labeling mechanism. Traditional deterministic models (like segmentation powered by a UNet \citep{ronneberger2015unet}) attempt to learn a discriminative score from known positives and sampled pseudo-negatives, which separates the observed positive labels from the particular unlabeled pixels chosen as background. In the positive-only setting, this score should therefore be interpreted as a pseudo-label-dependent ranking function. By contrast, we utilize conditional flow matching, a parametric generative model, to implicitly sample directly from the marginalized distribution $\pi(p|d)$ by learning from the empirical distribution of occurrences across all observed geo-images.

\begin{figure}
    \centering
    \includegraphics[width=1\linewidth]{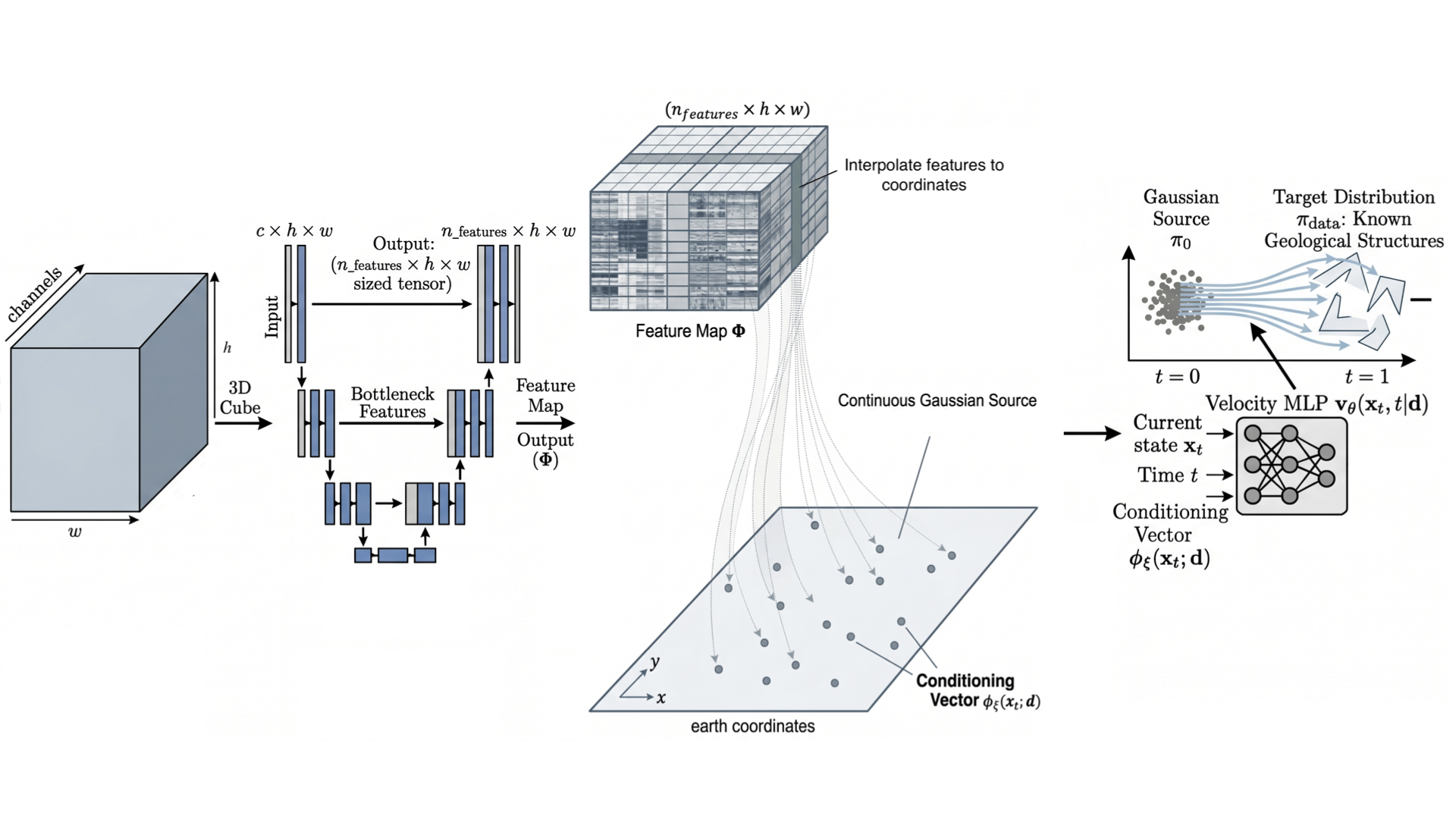}
    \caption{Overview of the GeoCFM workflow. Multimodal geoscience data are processed by a UNet for feature extraction. The features are then sampled at random source distribution coordinates. The sampled features provide the contextual conditioning input to the MLP Eq.~\eqref{eq:velocity} that determines the velocity for the flow. The output is the prediction point cloud. The UNet and MLP train jointly via minimization of Eq.~\eqref{eq:cfm_loss}.}
    \label{fig:workflow}
\end{figure}

\section{Geospatial Conditional Flow Matching (GeoCFM)}

GeoCFM \citep{EliasofHaber2026GeoCFM} constructs a conditional spatial density $\pi(p|d)$ by mapping a simple base distribution into an occurrence distribution conditioned on the geo-image $d$. The following sections summarize the formulation and specify our geographic-domain modifications.

\subsection{Continuous Normalizing Flows via Flow Matching}
GeoCFM generates a set of coordinate positions by learning a continuous-time velocity field that transports particles from a source distribution to the target spatial distribution. Let $x_t \in \mathbb{R}^2$ represent the flowing particle coordinates at time $t \in [0,1]$. Conditional flow matching defines a time-dependent vector field $v_{\theta}(x_{t},t|d) \in \mathbb{R}^{2}$ that governs an Ordinary Differential Equation (ODE) \citep{Lipman2023FlowMatching,Tong2023CFM}
\begin{equation}\label{eq:ODE}
\frac{dx_t}{dt} = v_{\theta}(x_t, t|d), \quad x(0) \sim \pi_0.
\end{equation}
By integrating this ODE from $t=0$ to $t=1$, we push forward samples from the base distribution $\pi_0$ into the target distribution of observed occurrences $\pi_{data}$.

To train this vector field stably and without the need for costly simulation during the forward pass, we construct a probability path. We define a linear interpolation between a random sample $z$ drawn from a chosen source distribution and a true observed geological data point $x_1$
\begin{equation}
x_{t} = t x_{1} + (1-t)z, \quad t \sim \text{Unif}[0,1].
\end{equation}
The optimal target velocity along this straight-line trajectory is constant and is simply defined as the difference between the target and the source: $v^{*} = \dot{x}_t = x_{1} - z$. The network parameters $\theta$ are therefore optimized by regressing the predicted velocity field against this target velocity via a simple mean-squared error loss
\begin{equation}\label{eq:cfm_loss}
\begin{split}
\mathcal{L}_{CFM}(\theta)
&= \mathbb{E}_{d}\,\mathbb{E}_{x_1 \sim \pi_{data}(\cdot|d)}\,\mathbb{E}_{z \sim \pi_0}\,\mathbb{E}_{t \sim U[0,1]}\\
&\quad \left[ \left\| v_{\theta}(x_{t},t|d) - (x_{1}-z) \right\|_{2}^{2} \right].
\end{split}
\end{equation}

This simulation-free training objective does not require ODE integration during training and is compatible with sparse coordinate targets. All experiments in this work use the Adam \citep{kingma2014adam} optimizer for $1200$ epochs, with a decaying learning rate, starting at $3\times10^{-4}$, and a $3\times$ reduction when the validation loss does not decrease for $30$ epochs.

\subsection{A Domain-Aligned Source Distribution for Geographic Domains}
The GeoCFM formulation \citep{EliasofHaber2026GeoCFM} uses a Gaussian source distribution $\mathcal{N}(0,I_2)$, as is common in flow matching and diffusion modeling \citep{Ho2020DDPM,Song2021ScoreSDE,Lipman2023FlowMatching}.

In our framework, point coordinates are normalized to the range $[0, 1]^2$ relative to the boundaries of the extracted geo-image patch. If we initialize particles from a standard Gaussian centered at $0$, the vast majority of the source points will lie outside the $[0,1]^2$ physical computational domain in the early stages of flow integration. Points outside the domain lack proper physical context from the underlying geo-image, leading to erratic velocity predictions and unstable integration paths as the particles are forced inward.

To resolve this, we use the uniform source distribution so that particles sit within the region of valid conditioning data
\begin{equation}\label{eq:source_dist}
z \sim \mathrm{U}_{[0,1]^2}.
\end{equation}
This choice places the initial particles within the available computational domain, so that conditioning features can be evaluated at their starting coordinates.

\subsection{Contextual Conditioning and Boundary Mechanics}
To bridge the gap between continuous 2D point coordinates and dense gridded raster data, GeoCFM relies on an image-conditioned point transport architecture related in spirit to point-based image modules and point-set generative modeling \citep{Kirillov2020PointRend,Yang2019PointFlow}. The key methodological feature, and difference from standard image generation, is using high-dimensional image conditioning for a flow in $\mathbb{R}^2$. The learned output is a spatial distribution rather than a generated image, which is beneficial in terms of posterior sampling and understanding the uncertainty. A deep convolutional UNet $F_\xi \: : \: \mathbb{R}^{C \times H \times W} \rightarrow \mathbb{R}^{N_\text{features} \times H \times W}$ first processes the multi-channel geo-image $d$ to produce a dense, feature tensor $\Phi_\xi(d) \in \mathbb{R}^{N_\text{features} \times H \times W}$.

For every flowing point $x_t$ in a batch of $N$ points, we extract a local feature vector $\phi_\xi(x_t; d) \in \mathbb{R}^{N_\text{features}}$ from this tensor using continuous bilinear interpolation. This local spatial context, alongside the particle's current coordinates and a sinusoidal time embedding $e(t)$ with $N_\text{freq}$ frequencies, is concatenated and fed into a shared point-wise Multilayer Perceptron (MLP) velocity head $h_\psi \: : \:\mathbb{R}^{N_\text{features}+2+N_\text{freq}} \rightarrow \mathbb{R}^2$
\begin{equation}\label{eq:velocity}
v_{\theta}(x_t, t|d) = h_{\psi}\big( [\phi_{\xi}(x_t; d), x_t, e(t)] \big).
\end{equation}
Figure~\ref{fig:workflow} presents a visual summary of our proposed GeoCFM workflow.
The single-scale experiments use the same three-level UNet, $F_\xi$, with three residual blocks per level (channels: $[48, 96, 192]$) and $N_\text{features}=128$. Each residual block is composed of two $3{\times}3$ convolutions followed by GroupNorm and SiLU activations. The flow velocity head is a three-layer point-wise MLP with SiLU activations and a hidden dimension of $256$. The time embedding dimension is selected as $64$.

\paragraph{The One-Sided Context Problem.} This architectural reliance on the UNet introduces a critical boundary issue. For source points at or near the geographic boundary of an extracted training patch, the receptive field of the UNet is ``one-sided''---no geophysical information is available outside the bounds of the patch. Consequently, points near the boundary receive conditioning features largely influenced by the padding logic (e.g., zero-padding or reflection) rather than true earth data.

To prevent this artificial boundary logic from corrupting the learned spatial densities, we enforce a strict interior-only rule. During training, we discard target occurrence points located within a predefined margin of the patch boundary (outer $10\,\mathrm{km}$ for numerical experiments). During large-scale inference over massive regional mosaics, the boundary area of each patch prediction is similarly discarded, and patches are connected via their interior zones.

\section{Validation: Positive-Only Mineral Discovery}

Evidence of mineralization exists in multiple forms, including mine sites, locations with known grades or estimated tonnage, or national databases of mineral anomaly occurrences. Here, we use the gold and copper occurrences from the mineral anomaly database that cover Australia. The coordinates of the anomalies form the target distribution for training the GeoCFM. The contextual conditioning data, as shown in Figure~\ref{fig:data_modalities}, also cover all of Australia at a resolution $250\,\mathrm{m}$. The source distribution is given by Eq.~\eqref{eq:source_dist}. All these are ingredients for training GeoCFM through Eq.~\eqref{eq:cfm_loss}.

To ensure a rigorous evaluation and prevent spatial autocorrelation leakage, large blocks of $144\text{ km} \times 144\text{ km}$ are strictly reserved for validation, while the remainder of the Australian continent is used for training. During training, we extract $96 \times 96 \text{ km}$ patches selected randomly across the available training area. Assuming each patch is shifted $12.5\text{ km}$ from its neighboring patch (large overlap), the training and validation sets contain $37817$ and $4554$ patches, respectively. The relatively large patch size is selected to make sure almost all patches contain some mineral occurrences so that a training objective is defined, which in turn ensures the training and validation distributions of observed data are truly randomly selected blocks, instead of being biased towards known occurrences.
We use volume-preserving, reversible data augmentations by flipping and rotating the data and coordinates.

Because GeoCFM is trained on observed positives without labeling the remaining locations as negative, it avoids introducing additional bias through pseudo-negative sampling. However, the learned density remains conditioned on the historical and observational biases present in the positive labels.

\begin{figure}
    \centering
    \includegraphics[width=0.95\linewidth]{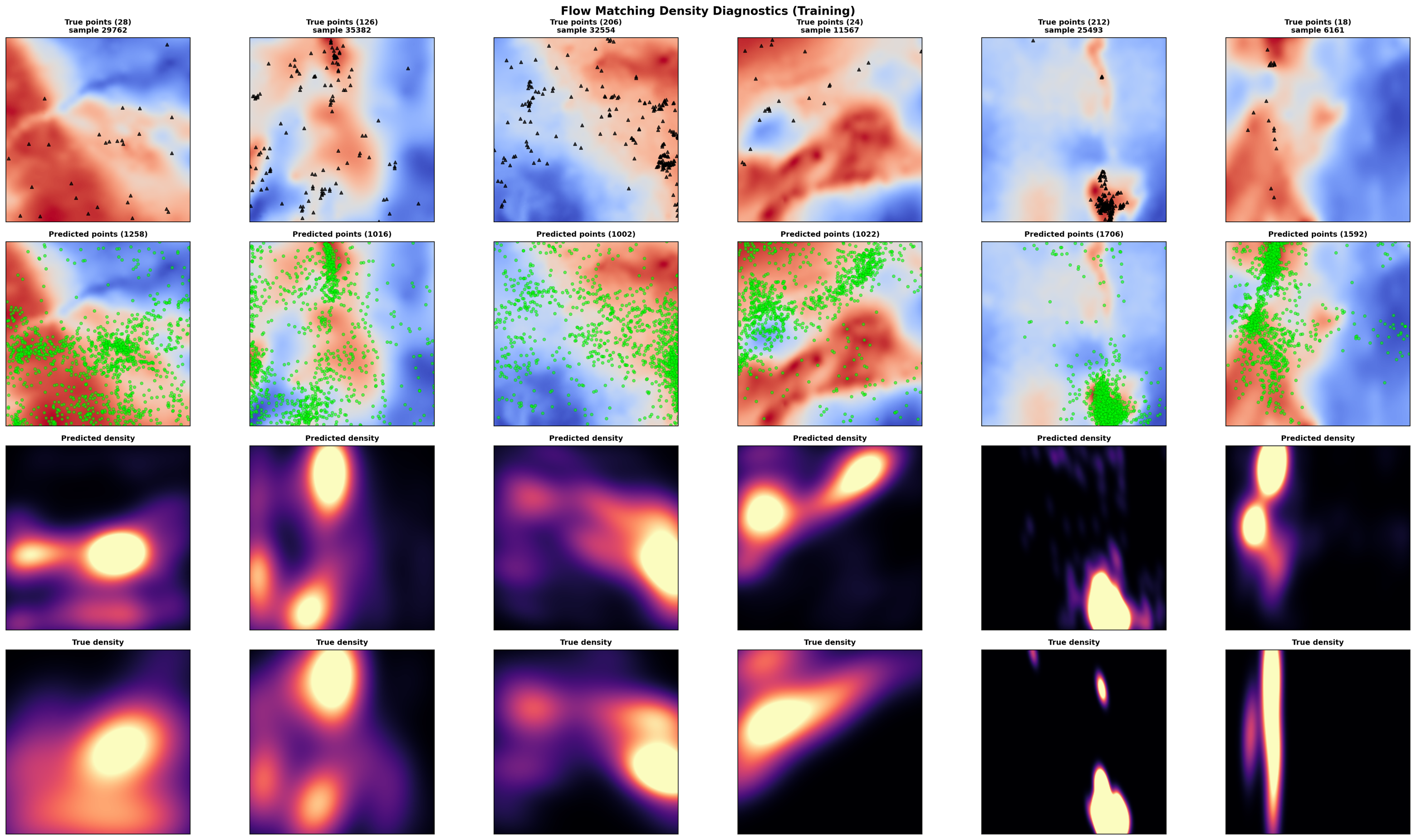}
    \caption{Mineral Discovery Training Diagnostics. From top to bottom: (1) Ground truth gold and copper mineral anomalies (black points) overlaid on a local gravitational anomaly map; (2) GeoCFM-generated point samples (green); (3) Predicted kernel density derived from the GeoCFM samples; (4) Empirical kernel density of the known anomalies. Most patches show a predicted kernel density that includes at least the known training positives, and some new, potentially mineralized areas.}
    \label{fig:mineral_train}
\end{figure}

\begin{figure}
    \centering
    \includegraphics[width=0.95\linewidth]{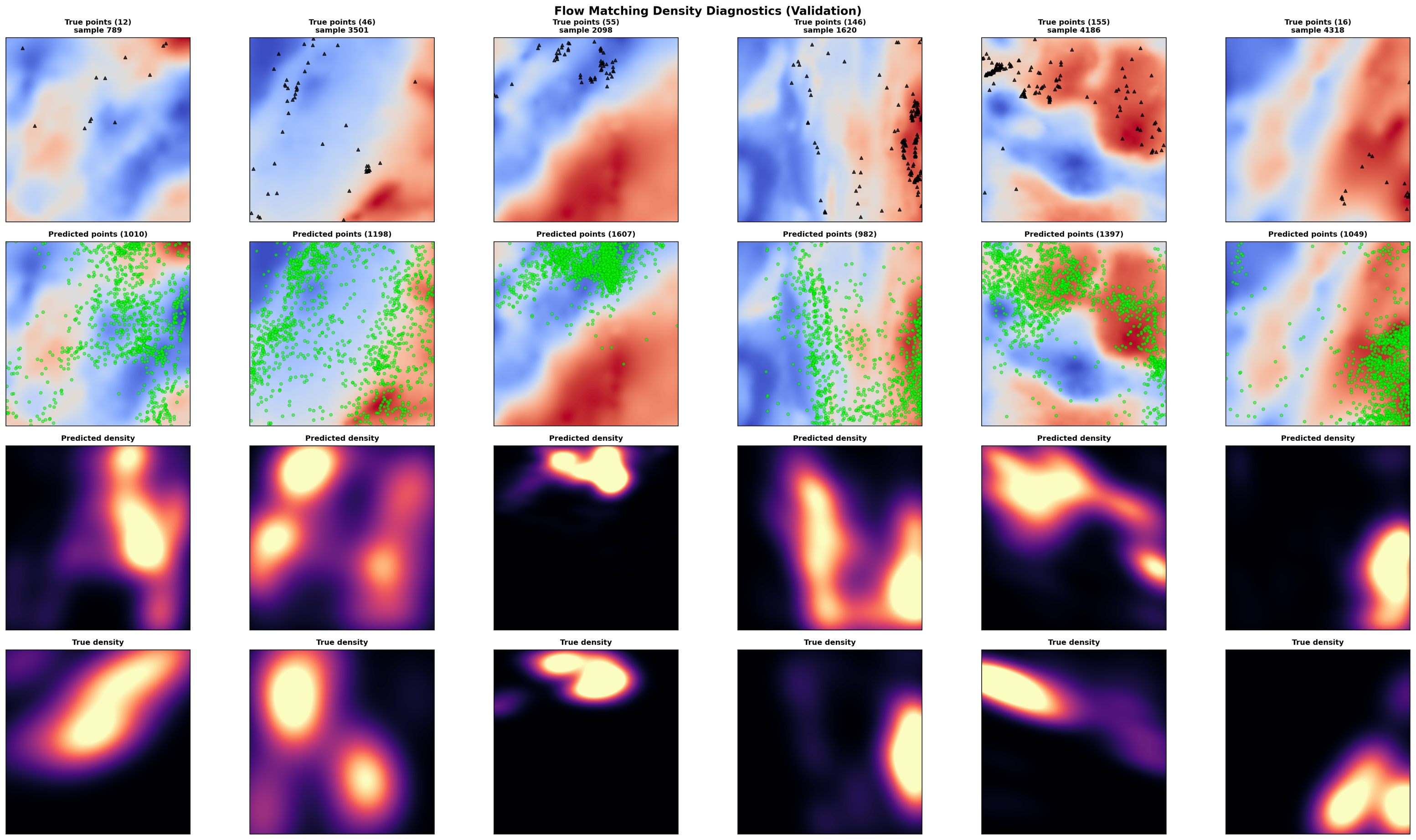}
    \caption{Mineral Discovery Validation Diagnostics. The layout follows Figure~\ref{fig:mineral_train}. Evaluated on strictly unseen, spatially disjoint $96 \times 96$ km tiles, GeoCFM assigns elevated density near several held-out mineral occurrences. Some predicted densities are spatially broad; this does not by itself establish calibrated geological uncertainty.}
    \label{fig:mineral_validation}
\end{figure}

Figures~\ref{fig:mineral_train} and~\ref{fig:mineral_validation} illustrate the targets and prediction point clouds (plotted on top of one of the conditioning data modalities), as well as kernel density (KDE) estimates of the point clouds. Once the networks are trained, inference follows by integrating the ODE Eq.~\eqref{eq:ODE} with a velocity given by Eq.~\eqref{eq:velocity}, starting at a large number of points from the source distribution, which may be significantly larger than the number of true points corresponding to the patch. The KDE computation uses this large number of points at the final time step $t=1$.

In the training blocks (Figure~\ref{fig:mineral_train}), generated samples concentrate near known positives while also assigning density to nearby geologically similar regions.
Density in areas without catalogued occurrences may indicate candidate targets, but cannot establish that mineralization is present.

Successful validation (Figure~\ref{fig:mineral_validation}) predicts at least many of the known validation points and also assigns density to locations without catalogued anomalies. A fundamental challenge in positive-only learning is that we cannot directly measure if a prediction outside the validation points is a true positive or a false positive. We discuss this issue in more detail in the discussion section.

\section{Geological Structure Knowledge Completion}

Moving beyond the prediction of discrete, point-like anomalies such as mineral deposits, we expand GeoCFM to tackle spatially extended structures. Geological structures such as major faults, shear zones, and tectonic plate boundaries inform interpretations of regional geological history and can provide inputs for downstream applications like mineral prospectivity mapping and seismic hazard assessment. The experimental setup is the same as for the positive-only mineral discovery problem.

\subsection{The Challenge of Noisy, Incomplete Structural Data}
We utilize the comprehensive ``Major crustal boundaries of Australia'' dataset provided by Geoscience Australia \citep{DoublierKorsch2024}. These mapped linear features represent ancient tectonic margins, shear zones, and crustal breaks, interpreted over decades from multiple datasets: deep seismic reflection profiles, geological outcrops, drill holes, and continental-scale potential field data (gravity, aeromagnetics, and magnetotellurics).

However, structural knowledge of this scale is inherently incomplete and represents a highly noisy, positive-unlabeled learning problem. As the authors of the dataset explicitly note:
\begin{quote}
``For some of these boundaries, a high level of confidence can be placed on the location, whereas the location of other boundaries can only be considered to have medium or low confidence. In other areas, especially in regions covered by thick sedimentary successions, the locations of some crustal boundaries are essentially unconstrained.''
\end{quote}
They further emphasize that the data are dynamic and require continuous refinement as new geophysical data become available. Consequently, utilizing structural data ``as-is'' as a static input feature for downstream machine learning introduces severe label noise. For example, assuming that a gap in the mapped fault line means that no fault exists can lead to learning from incorrect labels.

Our objective is to utilize GeoCFM to predict, interpolate, and complete these uncertain structural boundaries. If successful, the model suggests possible completions and produces probabilistic structural hypotheses, derived directly from geophysical, geochemical, and topographical observables and conductivity inversions.

\subsection{Experimental Setup and Spatial Splitting}
All structural information in the Geoscience Australia dataset is provided as sequences of point coordinates defining the linear features. GeoCFM treats this exactly as it treats mineral deposits: as a spatial point cloud. The model takes a sample from the uniform source distribution Eq.~\eqref{eq:source_dist} and transports it across the 2D plane, conditioned on a localized patch of multi-modal geophysical, geochemical, topographical, and conductivity maps. The target distribution comprises the point coordinates that define the crustal boundaries within that specific patch.

\subsection{Analysis of Structural Reconstructions}
\begin{figure}[!t]
    \centering
    \includegraphics[width=0.95\linewidth]{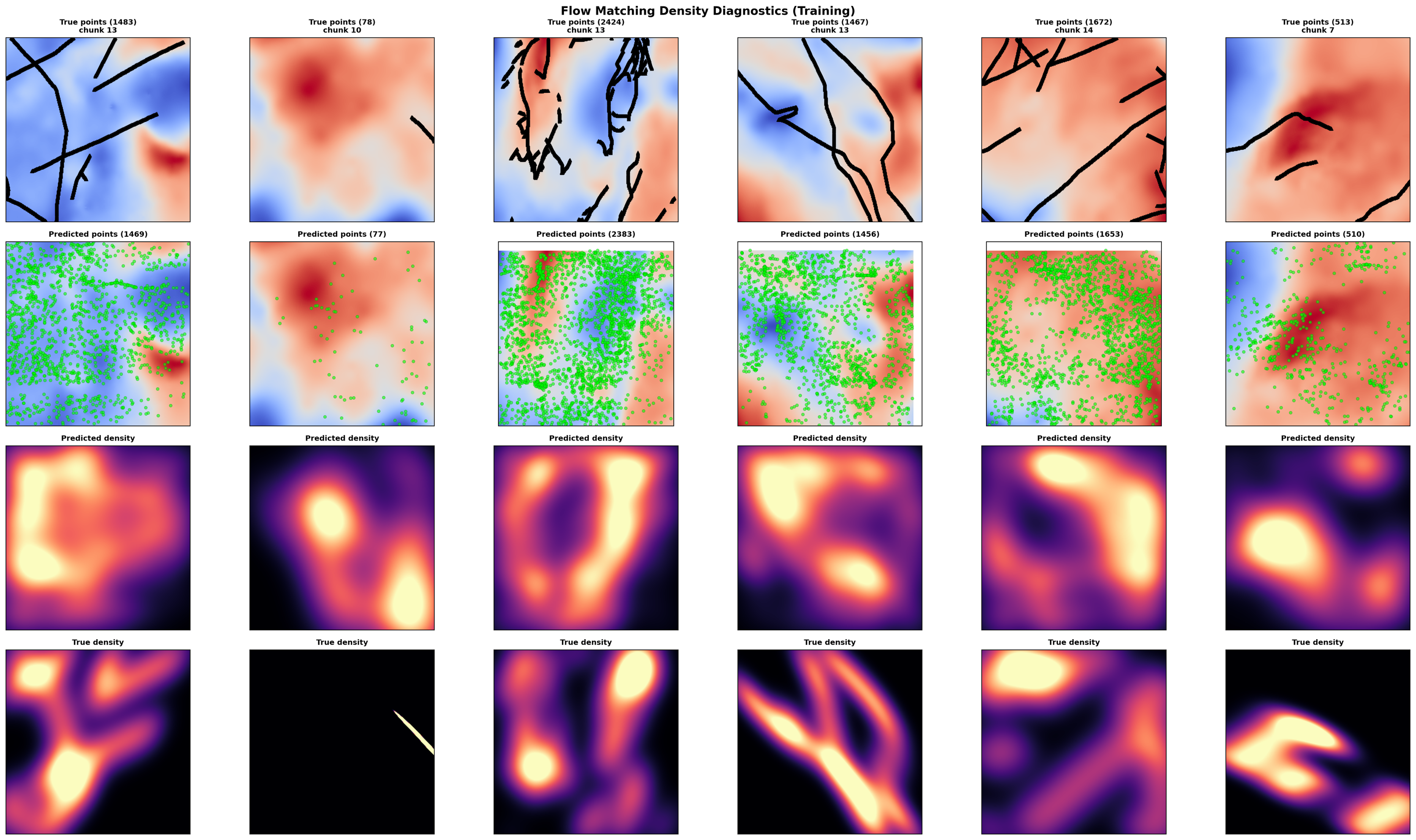}
    \caption{Structural Knowledge Completion Training Diagnostics. From top to bottom: (1) Ground truth crustal boundaries (black lines/points) overlaid on a local magnetic anomaly map; (2) GeoCFM-generated point samples (green); (3) Predicted kernel density derived from the GeoCFM samples; (4) True empirical kernel density of the input data. Generated samples follow several branches of the mapped structural features.}
    \label{fig:struc_train}
\end{figure}

\begin{figure}[!t]
    \centering
    \includegraphics[width=0.95\linewidth]{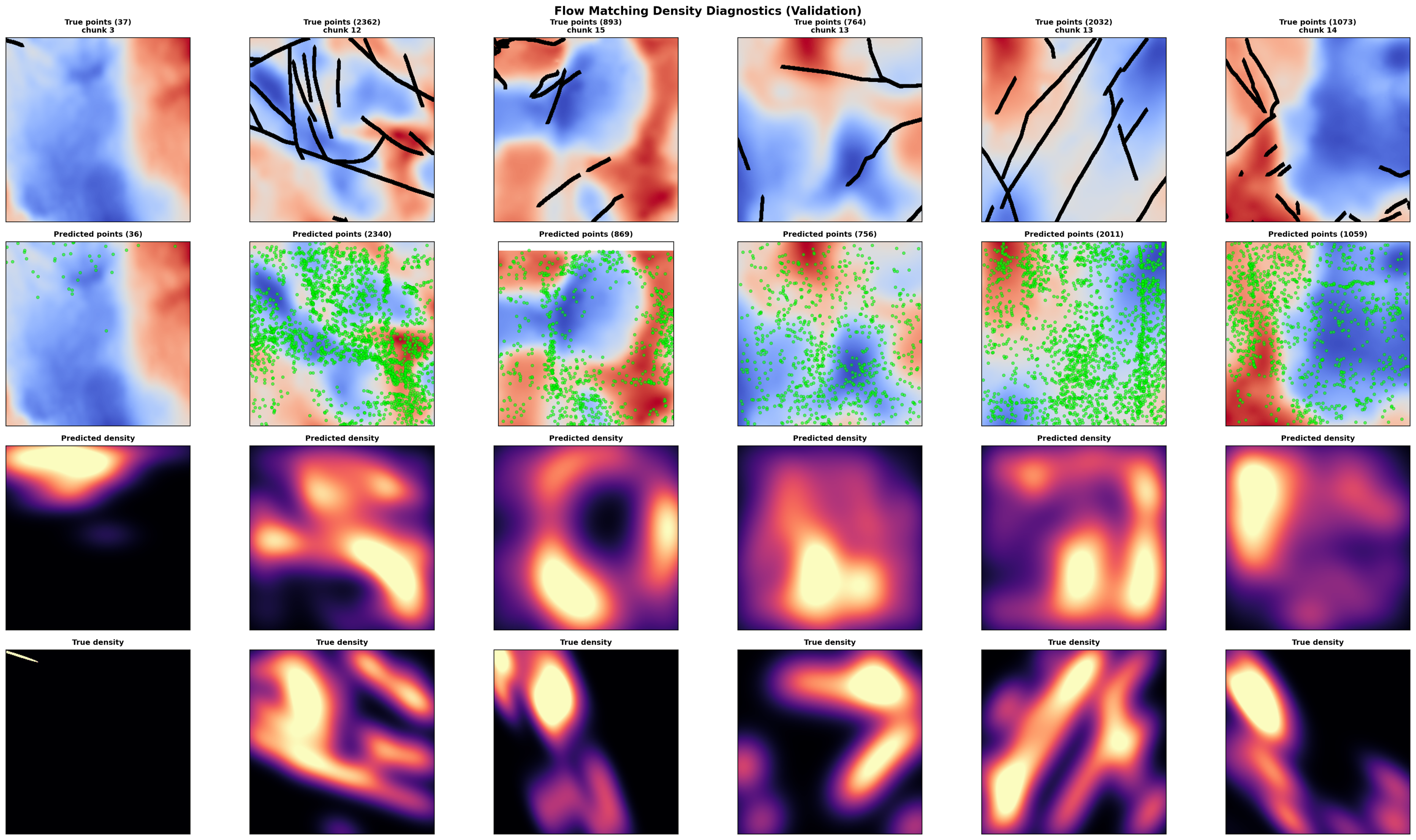}
    \caption{Structural Knowledge Completion Validation Diagnostics. The layout follows Figure~\ref{fig:struc_train}. On unseen, spatially disjoint $96 \times 96$ km tiles, GeoCFM generates point clouds whose high-density regions overlap many held-out structural features and often follow coherent linear trends. Predictions are solely from geophysical, geochemical, topographical, and conductivity map conditioning, without guidance points. Broader predicted densities indicate less spatial concentration under the fitted model, but are not a calibrated estimate of subsurface uncertainty.}
    \label{fig:struc_val}
\end{figure}

Figures~\ref{fig:struc_train} and~\ref{fig:struc_val} illustrate the training and validation structural features overlaid on corresponding gravitational maps. The underlying gravity data highlights a variable relationship between the mapped structures and the geophysical observations: structural features sometimes coincide with sharp gravitational gradients (indicating a contrast in density across a fault), and sometimes they cross-cut domains without any visible magnetic signature at all, motivating the use of multiple conditioning modalities.

As seen in the predicted point clouds (green dots), GeoCFM places samples along several branching structural trends. It does not scatter points randomly, nor does it collapse into a single point; the learned flow transports the two-dimensional uniform source toward spatial distributions concentrated near structural lineaments.

Furthermore, the continuous kernel density estimates derived from the GeoCFM samples provide a smoothed map of the predicted structural density. This predicted density map serves as a spatial summary of the fitted density. Where the data provide strong evidence for a boundary, under the learned model, the predicted density is tight and sharply focused. In weakly constrained regions, the density broadens, sometimes extending beyond the mapped features, and hypothesizing new features. Uncertainty due to other causes remains. Because it never sees negative samples, the model can assign density to unmapped portions of a structure without being penalized for predicting boundaries where humans have not yet drawn them.

\section{Spatial Prior Knowledge, Weighting, and Multiscale Flows}
\label{sec:multiscale}

At inference, the single-scale flow transports all initialized particles within the domain of a tile, regardless of whether the tile contains recorded mineral occurrences. To generate continental-scale mosaics, we process $96\text{ km} \times 96\text{ km}$ tiles and combine the overlapping predictions.

If each tile receives the same number of source particles, its predicted density has the same total sample mass before mosaicking. Thus, equal per-tile particle budgets impose a uniform allocation across tiles, irrespective of differences in regional occurrence frequency. They do not imply that the density within each tile is uniform.

\begin{figure}
    \centering
    \includegraphics[width=0.75\linewidth]{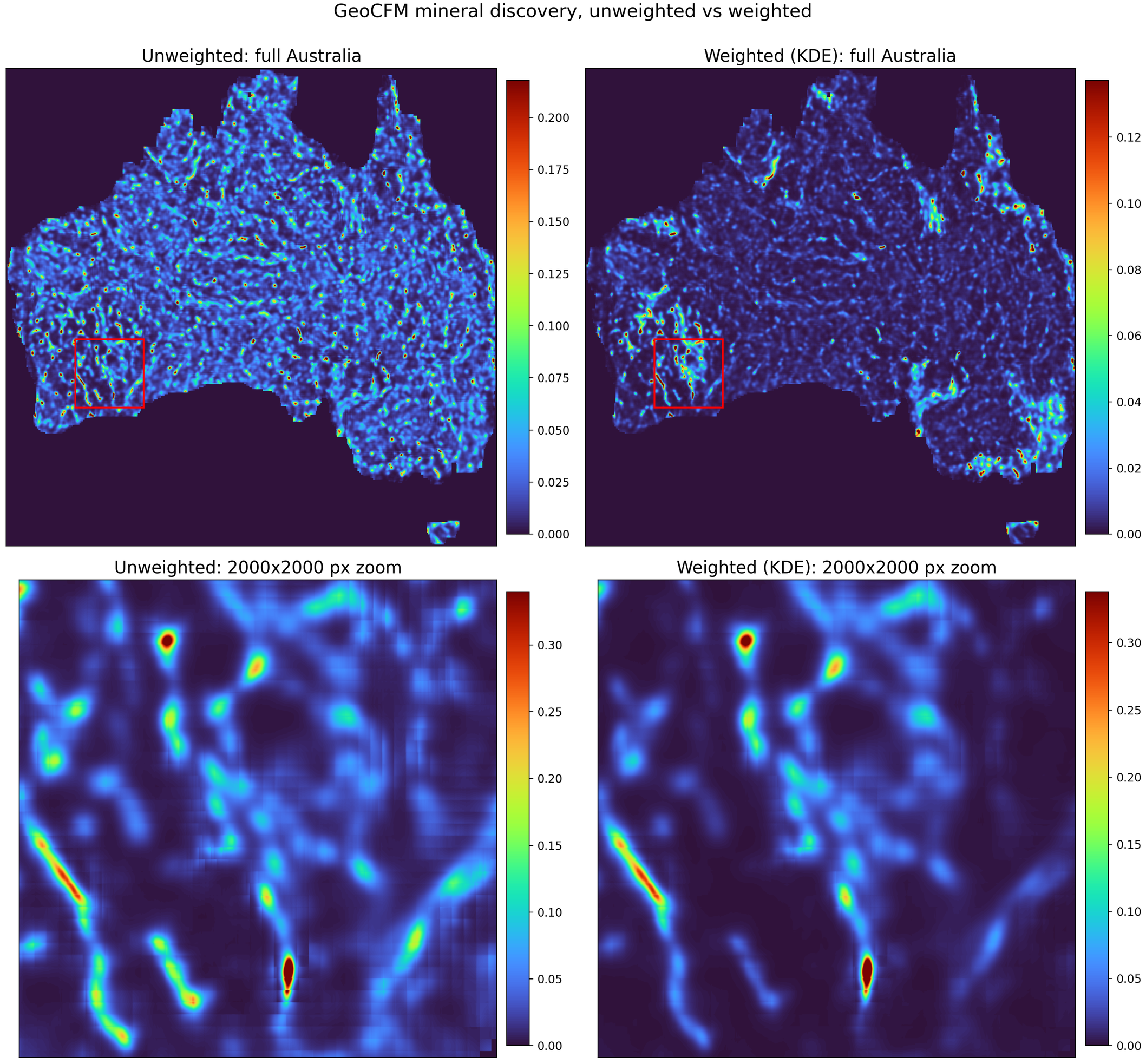}
    \caption{The effect of stitching local predictions. Plain stitching induces a spatially uniform prior on the mineralization (left column). Applying a soft weighting per tile before stitching, based on the known mineralization density, changes the relative weighting of regions but does not change the within-tile pattern (right column).}
    \label{fig:weighting_prior}
\end{figure}

Currently known mineralization is far from spatially uniform, due to geological history, but also due to non-geological factors like access to infrastructure, mining regulations, and historical bias. The simplest alternative is to include the spatial distribution of known mineralization. For instance, in Figure~\ref{fig:weighting_prior}, the kernel density estimate for each inference patch is multiplied by a factor that increases linearly from $0.2$ to $1.0$ with the number of known-occurrence pixels in the patch, while clamping the number of normalization pixels between $10$ and $250$. This weighting changes the relative contribution of different tiles to the combined map, but leaves the normalized spatial pattern within an individual tile unchanged.

Spatial weighting alone cannot redistribute particle mass outside an individual tile. A single flow on the full-resolution continental data cube would be computationally expensive. We therefore introduce a multiscale model that first allocates particles using coarse regional data and then refines their distribution within higher-resolution tiles.

At a sufficiently coarse resolution, the entire study region can be represented in one geo-image. We use a multiresolution pyramid to combine transport over this regional domain with successive local refinements at higher resolution. This extension uses a single shared, level-conditioned velocity neural network. The extension is illustrated on a U.S. gold and copper occurrence dataset (MRDS/MAS--MILS) \citep{usgs_mrds} and data cubes from the USGS Earth Mapping Resources Initiative (Earth MRI) \citep{usgs_earthmri}.

\subsection{A Shared Flow across Spatial Scales}
We construct a four-level multiresolution pyramid of geospatial data, ranging from a coarse representation of the full study area to progressively finer local images. At the coarsest level, the flow operates over the entire spatial domain, allowing particles to move between distant regions and capture the large-scale patterns in the data and the spatial distribution of mineral occurrences. At finer levels, the flow operates on overlapping tiles, just like the single-scale approach, where higher-resolution geoscience data allows particles to be redistributed within increasingly localized regions. The tiles on finer levels have the same number of pixels, so they decrease in physical extent as we move to finer levels. The key distinction from independently trained tile-based flows is that the spatial distribution obtained at one scale informs the allocation of particles at the next finer scale. This provides a mechanism for combining continental-scale spatial structure with local geophysical, geological, and geochemical information.

We train a single velocity network shared across all scales. The network is conditioned on the geospatial data and an additional scalar that indicates the resolution level. A $128$-dimensional sinusoidal embedding of the scale indicator is provided to each residual block. The embedded scale is also concatenated into the point velocity head along with the sampled image features, global coordinates, and time embedding. This scale conditioning allows the network to learn different transport behavior depending on the spatial extent and resolution of the input, while sharing information across scales. All particle coordinates are represented in one shared coordinate system that spans the full continental-scale domain.

Training follows the conditional flow matching formulation introduced earlier with one important modification: since the spatial displacement between source and target points differs substantially between continental and local scales, we normalize the flow matching loss separately for each resolution level
\begin{equation}
\label{eq:multiscale_loss}
\mathcal{L}_{\mathrm{CFM-MS}}=
\frac{1}{L}\sum_{\ell=0}^{L-1}
\frac{\sum_{i\in\mathcal{P}_\ell}\|v_\theta(x_{t_i},t_i\mid d_i,s_\ell)-u_i\|_2^2}
{\sum_{i\in\mathcal{P}_\ell}\|u_i\|_2^2 + \epsilon},
\end{equation}
where $L$ is the number of resolution levels, $\mathcal{P}_\ell$ denotes the training samples at level $\ell$, $s_\ell$ is the corresponding scale indicator, and $u_i$ is the target displacement. A small stabilization constant $\epsilon$ is added to prevent issues with tiles that may have few and very low displacement targets. Normalizing by the total squared target displacement at each level prevents the larger transport distances at coarse resolutions from dominating the training objective. Training batches contain samples from all levels, enabling the shared network to learn transport across the full range of spatial scales.

\subsection{Hierarchical Coarse-to-Fine Sampling}
\begin{figure}
    \centering
    \includegraphics[width=0.75\linewidth]{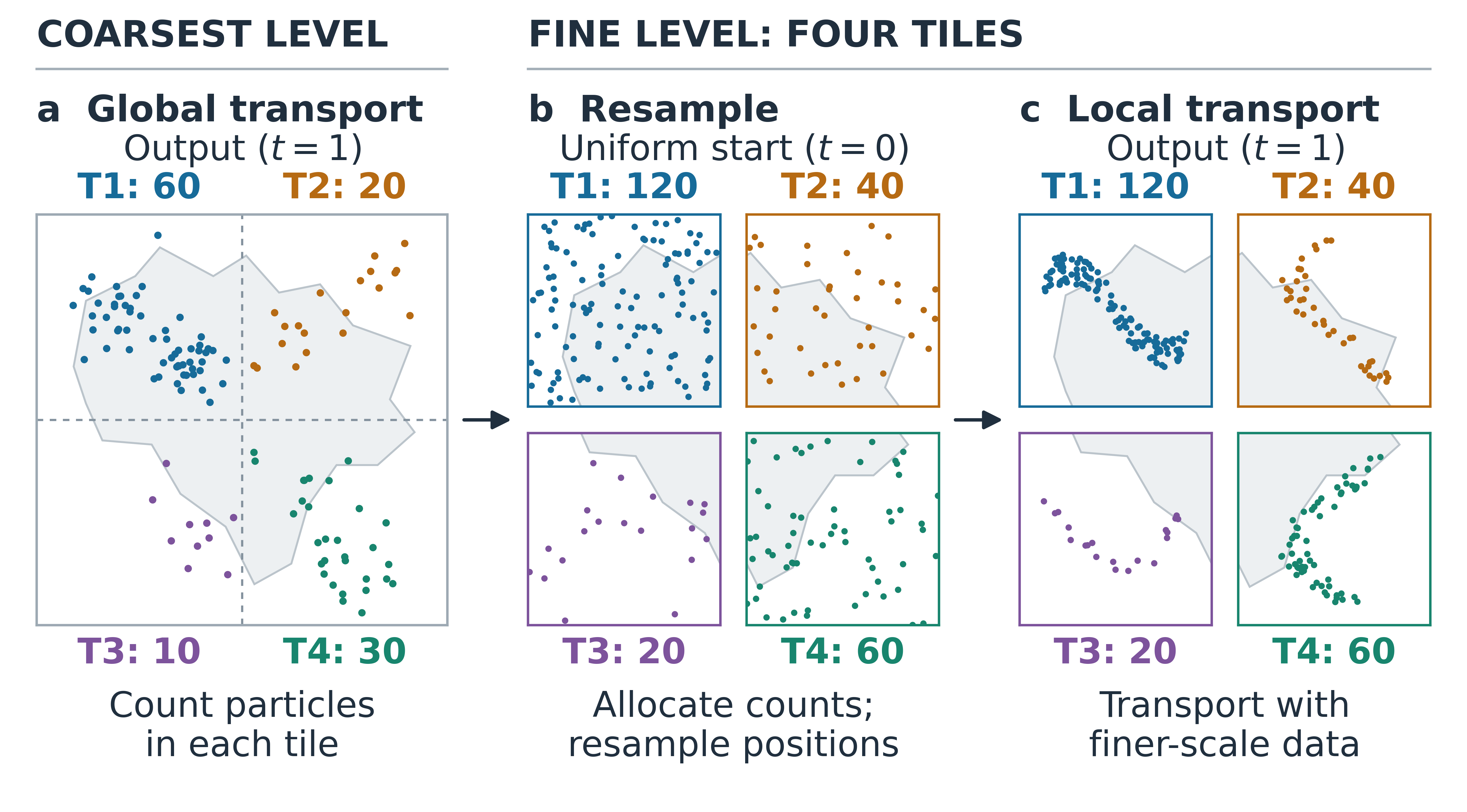}
    \caption{Illustration of two-level multiscale transport. (a) Particle counts after global transport inference on the coarsest level determine the new particle budgets for the finer tiles. (b) Source distribution is resampled uniformly within each tile. (c) The new particles are transported using finer-resolution conditioning. Inference at all levels uses the same level-conditioned flow.}
    \label{fig:multiscale_transport}
\end{figure}

Inference proceeds from coarse to fine. At the start on the coarsest level, the particles are initialized uniformly over the full continental-scale domain, then transported using the learned velocity field for the coarsest scale and low-resolution data. The distribution of particles at $t=1$ determines how many particles are allocated to each individual tile at the next finer resolution. Regions receiving more particles at the preceding level receive a larger sampling budget. Importantly, particles are not directly propagated from one resolution to the next. Instead, their spatial distribution determines the number of new particles at $t=0$, which are then uniformly distributed within each tile and transported using the higher-resolution geospatial conditioning. Consequently, the finer-scale flow can redistribute particles according to local geological and geophysical features while retaining the regional weighting established at coarser scales. See Figure~\ref{fig:multiscale_transport} for an overview of the multiscale process. To avoid excluding tiles assigned no particles by the preceding level, we initialize a small number of particles in those tiles as well.

\subsection{Example: Mineral Discovery}
The dataset contains $83{,}542$ gold and copper occurrence records and the geospatial conditioning consists of eight channels: gravity, magnetic, topographic, and radiometric information. The original $1551\times3534$ grid is reduced to four resolutions with mineral occurrence counts aggregated consistently across scales; see Table~\ref{tab:multiscale_diagnostics}. The coarsest level covers the entire study area, while finer levels use overlapping $128\times128$-pixel tiles with additional surrounding context. This experiment is intended to demonstrate the multiscale methodology and the coarse-to-fine sampling procedure.

\begin{figure}[htb]
\centering
\includegraphics[width=\linewidth]{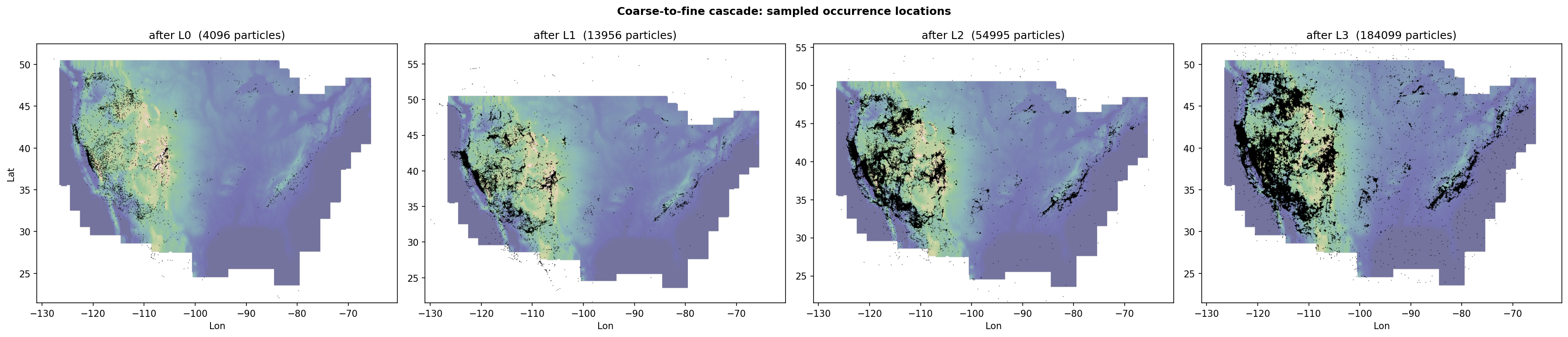}
\caption{Coarse-to-fine multiscale continuation from left to right. Each figure shows the predicted particles after inference at each level, overlaid on the topography map.}
\label{fig:multiscale_cascade}
\end{figure}

Table~\ref{tab:multiscale_diagnostics} displays the basic information per level and Figure~\ref{fig:multiscale_cascade} shows the particles at each of the four levels.

\begin{table}[htb]
\centering
\caption{Multiscale GeoCFM: grid information and number of particles for each level. The training losses are provided to indicate that flow-matching training achieved reasonable losses at each level.}
\label{tab:multiscale_diagnostics}
\begin{tabular}{crrr}
\toprule
Level & Grid ($H\times W$) & Training nMSE & Particles \\
\midrule
0 & $126\times288$ & $0.3190$ & $4{,}096$ \\
1 & $253\times576$ & $0.4359$ & $13{,}956$ \\
2 & $506\times1152$ & $0.4435$ & $54{,}995$ \\
3 & $1011\times2304$ & $0.4091$ & $184{,}099$ \\
\bottomrule
\end{tabular}
\end{table}

\begin{figure}[htb]
\centering
\includegraphics[width=\linewidth]{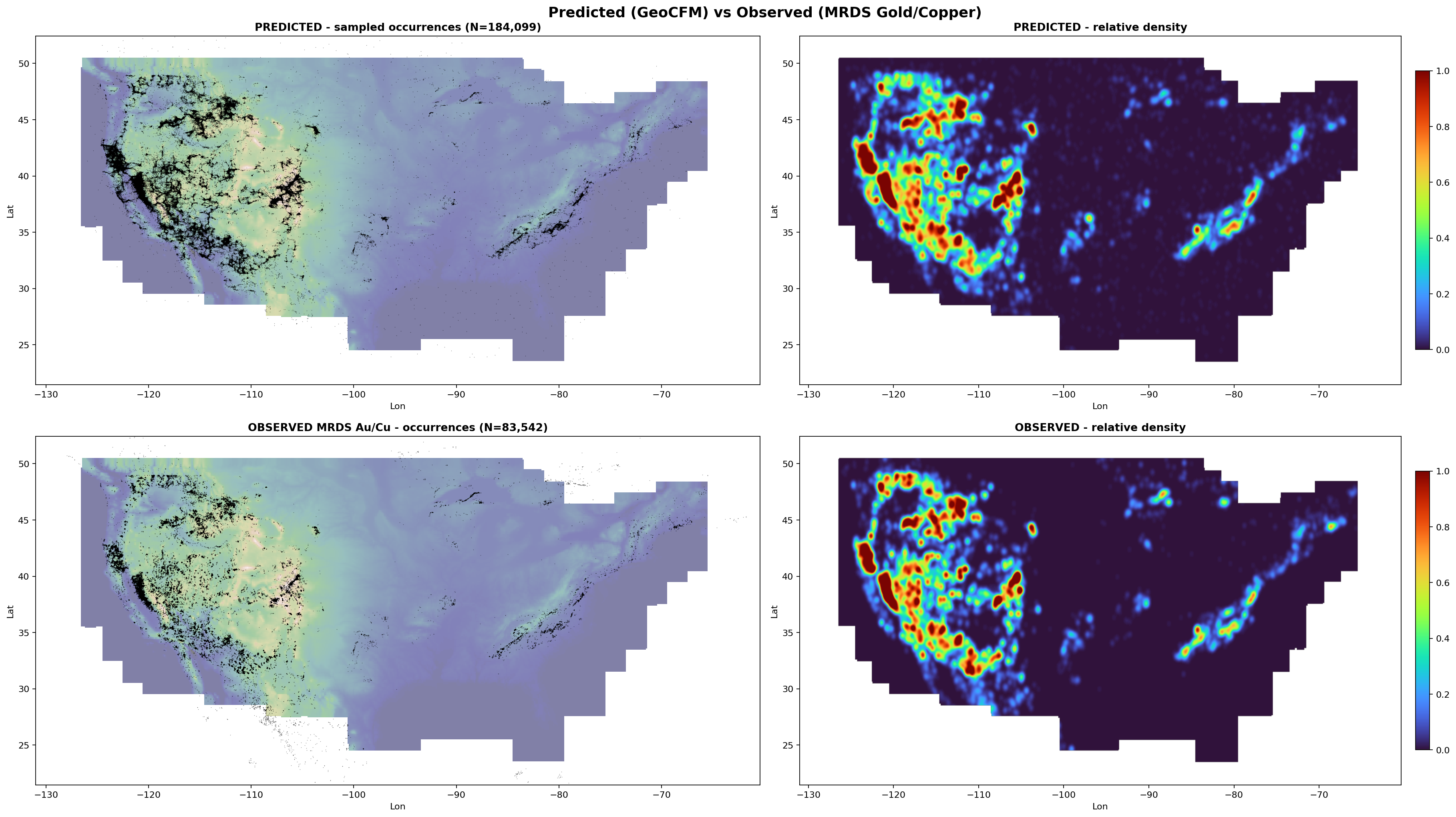}
\caption{Copper and gold mineral discovery using the multiscale approach (top row) and $83{,}542$ observed gold/copper MRDS records (bottom row). Left column: point locations; right column: empirical log-density maps.}
\label{fig:multiscale_comparison}
\end{figure}

Figure~\ref{fig:multiscale_comparison} shows the final particles and the MRDS records, including empirical densities derived from the points. Both show strong western concentrations and an eastern belt, while the generated distribution is more diffuse in some regions.

The experiment illustrates how particle allocation from a regional-scale flow can guide local high-resolution sampling. Unlike explicit weighting based only on known occurrence counts, this allocation is conditioned on the coarse geoscience data.

\section{Inference, Uncertainty, and Discussion}

The preceding sections use two inference schemes: independent geographic tiles for the Australian experiments, and hierarchical allocation of new fine-scale particles for the U.S. experiment. In both cases, the final prediction is a spatial density estimated from transported coordinates. This distinction between sampling variability and uncertainty in the geological target is important when interpreting the maps.

Flow matching inference samples the source distribution, integrates the ODE in time, and records the state at the terminal time $t=1.0$. Typically, when working with image generation or image processing applications in the geosciences, one sample is a high-dimensional image of size $H \times W$, and per-pixel sample means and standard deviations can be estimated by Monte Carlo sampling from the target distribution.

GeoCFM instead transports two-dimensional coordinates. Although a processed representation of the high-dimensional geoscientific data cube is used as contextual conditioning, the flow itself is defined in $\mathbb{R}^{2}$. Consequently, if the source distribution is represented by a sufficiently large number of random coordinates, the transported particles at $t=1$ densely resolve the learned two-dimensional pushforward distribution. With sufficiently many particles, the Monte Carlo variability of the estimated spatial density can be made small; it should not be confused with uncertainty about the underlying geology. The remaining uncertainty is instead dominated by the model specification and the data, including architectural choices, training procedures, data augmentation, and noise or incompleteness in the conditioning data and labels.

Several of these uncertainties may decrease gradually as additional geophysical and geochemical observations become available. As data coverage becomes denser and higher quality, the conditioning information may improve, and structural labels may also become more accurate and complete. Similarly, continued mineral exploration may reveal additional positive labels. However, these improvements do not remove the central difficulty of the positive-only setting. The experiments reported here do not provide a calibrated decomposition of these various sources of uncertainty.

Fundamentally, in a positive-only problem, it is unknown which fraction of all true mineral occurrences and structural features has already been observed and labeled. As a result, neither a reliable class prior nor the probability that a true positive is labeled can be estimated without additional assumptions. The labels are therefore incomplete in a way that is only partially identifiable: not only are some positives unobserved, but the extent of that incompleteness is itself unknown. In our setting, identifiability uncertainty may be more consequential than finite-particle sampling variability. Here, identifiability uncertainty refers to changes in the estimated density under different plausible assumptions about the positive-label mechanism.

In the absence of complete ground-truth positive labels and in the absence of negative labels in the validation domain, GeoCFM should be interpreted as a density-based discovery tool rather than a probabilistic classifier. By transporting the source distribution to the learned manifold of known positives, the model identifies regions of interest in the validation data that are geometrically plausible and consistent with the positive structures represented in the training set. We therefore interpret high-density regions as areas of stronger support under the fitted model and as candidate latent positives that may not yet be mapped. This does not imply that every high-density region corresponds to a true positive; rather, such regions are prioritized as plausible targets for further investigation. Conversely, low-density regions are less supported by the fitted model, but should not be interpreted as regions of zero uncertainty or as confirmed negatives.

Recall that GeoCFM is trained on observed positives, not on the complete and unobservable set of true positives. Therefore, the learned density approximates the observed positive-label distribution conditional on the available data. Interpreting this density as a true probability of occurrence requires additional assumptions about the observation and discovery process.

\section{Comparisons and Metrics}
\begin{figure}[htb]
    \centering
    \includegraphics[width=1\linewidth]{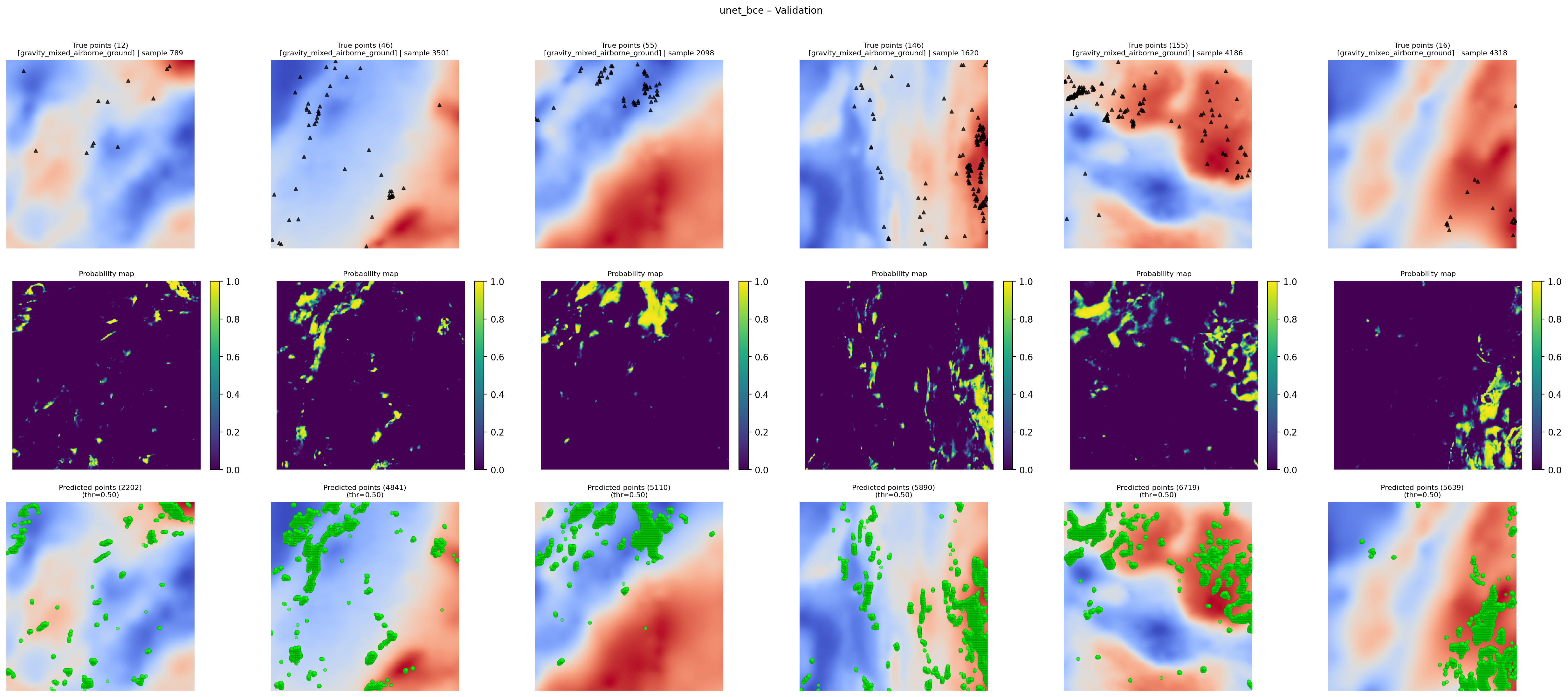}
    \caption{Validation results of training a UNet with binary cross-entropy on known positives (mineral anomalies) and randomly sampled pseudo-negatives. Compare to Figure~\ref{fig:mineral_validation}.}
    \label{fig:mineral_validation_unet}
\end{figure}

\begin{figure}[htb]
    \centering
    \includegraphics[width=1\linewidth]{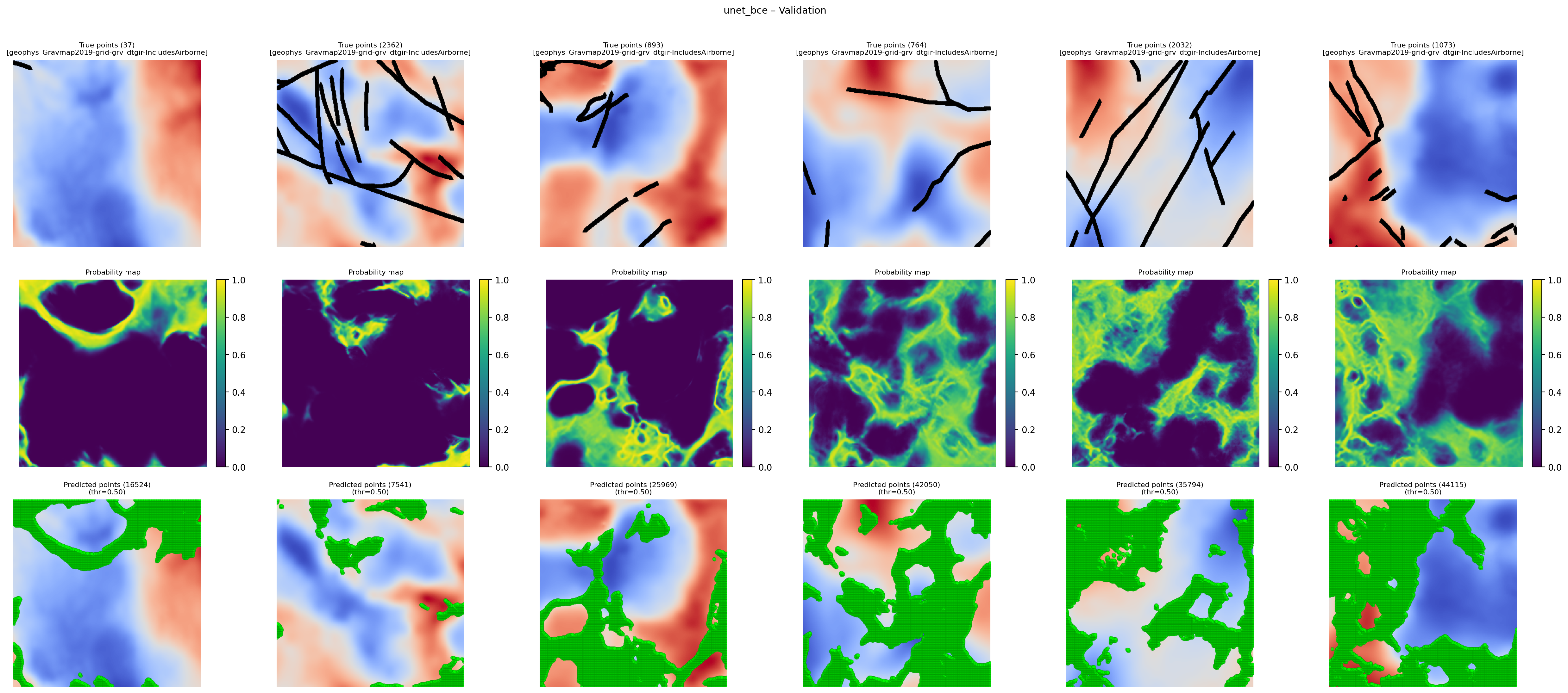}
    \caption{Validation results of training a UNet with binary cross-entropy on known positives (structures) and randomly sampled pseudo-negatives. Compare to Figure~\ref{fig:struc_val}.}
    \label{fig:structure_validation_unet}
\end{figure}

In this section, we present comparative results from training a UNet. For comparisons with one-class and non-conditional baselines, see \citet{EliasofHaber2026GeoCFM}. The UNet classifier uses the same input data and a comparable convolutional backbone, but is trained with a binary classification objective rather than a flow-matching loss. The targets for the binary cross-entropy loss are the known positives and randomly sampled unlabeled pixels, i.e., pseudo-negatives. That means that some of the negatives are actually undiscovered positives. Note that it is impossible to apply true class balancing for training, as we do not know the true ratio of positives and negatives. Instead, we used the ratio of known positives and unlabeled pixels to randomly sample points from each class. Figures~\ref{fig:mineral_validation_unet} and~\ref{fig:structure_validation_unet} display the results.

Using metrics to compare results is a fundamental problem for positive-only learning, and standard metrics do not apply. For GeoCFM, measuring the distance between the predicted points and the known positives using the Chamfer distance yields an optimal metric if all known positives are found and no new discoveries are predicted: a highly undesirable outcome. Another class of metrics looks at the density predicted at known positive locations. Suppose a density is very sharp only at known positives, and contains no new discoveries. Yet, the metric would be close to optimal. Both these outcomes are undesirable.

To make the above metrics informative, we would need to assume something about the class priors, which translates, in our context, to how many mineral occurrences or how much structure is still undiscovered.

Despite the difficulty of assessing the results of positive-only learning, we state two metrics that can show if a result is reasonable and different from randomly selecting points. The first metric is the enrichment factor based on densities and points. For a top-area fraction $f$, given as a percentage, let $\mathcal{A}_f$ be the set of pixels whose score is in the top $f\%$, and let $\mathcal{P}$ be the full set of known positive (mineralized/structure) pixels. The capture rate is
\begin{equation}
C_r(f)=\frac{|\mathcal{A}_f\cap \mathcal{P}|}{|\mathcal{P}|},
\end{equation}
and the enrichment factor for the known positives is defined as
\begin{equation}
E_\text{points}(f)=\frac{C_r(f)}{f/100}
=\frac{|\mathcal{A}_f\cap \mathcal{P}|/|\mathcal{P}|}{f/100}.
\end{equation}
Thus, $E_\text{points}(f)>1$ indicates that positives are concentrated in the top-ranked area relative to random spatial selection.

For density-based analysis, let $s_i\ge 0$ be the model score at pixel $i$, and define the normalized density $p_i=s_i/\sum_{j=1}^{N}s_j$, where $N$ is the number of pixels. The positive-vs-background density enrichment ratio is
\begin{equation}
E_{\text{density}}=\frac{\frac{1}{|\mathcal{P}|}\sum_{i\in\mathcal{P}} p_i}
{\frac{1}{N}\sum_{i=1}^{N} p_i}.
\end{equation}
A value greater than one means that the average predicted density at positives exceeds the average density across the map.

In summary, $E_{\text{density}}$ tells us if known positives are assigned above-background density, and $E_\text{points}(f)$ shows if known positives are concentrated in the top $f\%$ of the map.

The enrichment metrics in Tables~\ref{tab:enrichment_mineral} and~\ref{tab:enrichment_structure} should be interpreted with care. The pseudo-negative UNet often achieves higher enrichment at known positives, showing that it is a strong discriminative baseline for concentrating probability near the observed labels. However, in a positive-only discovery problem, this behavior may partly reflect overfitting to the incomplete label process: unlabeled regions are treated as negatives even though they may contain undiscovered or unmapped positives. GeoCFM, in contrast, produces broader (depending on the bandwidth) and more exploratory densities. Such predictions are penalized by known-positive enrichment metrics, but may be desirable when the scientific objective is to identify plausible latent positives beyond the current catalogue. The enrichment metrics therefore describe agreement with held-out known positives, but do not establish which method is better at identifying undiscovered targets.

Tables~\ref{tab:enrichment_mineral} and~\ref{tab:enrichment_structure} report known-positive enrichment on the Australian validation data. The pseudo-negative UNet has higher point enrichment at each listed area fraction, while GeoCFM yields above-background density enrichment across the reported KDE bandwidths. Neither metric evaluates unobserved mineral deposits or unmapped faults directly.

\begin{table}[ht]
\centering
\caption{Enrichment metrics for the mineral discovery problem.\\ (\textit{Interpretation note:} Values above one indicate enrichment relative to random spatial selection. However, these metrics reward concentration near known positives and may penalize plausible predictions in unlabeled regions; they should therefore be interpreted as sanity checks rather than complete performance measures. GeoCFM results are stable across kernel bandwidths (BW) in terms of the metrics.)}
\label{tab:enrichment_mineral}
\begin{tabular}{lrrll}
\toprule
Top\,\% & Method & BW\,(px) & $E_\text{points}$ & $E_{\text{density}}$ \\
\midrule
5 & GeoCFM & 1 & $3.22$ & $5.11$ \\
5 & GeoCFM & 2 & $3.31$ & $5.13$ \\
5 & GeoCFM & 4 & $3.53$ & $4.70$ \\
5 & GeoCFM & 8 & $3.79$ & $4.02$ \\
5 & UNet & --- & $8.53$ & $10.21$ \\
\midrule
10 & GeoCFM & 1 & $2.64$ & $5.11$ \\
10 & GeoCFM & 2 & $2.72$ & $5.13$ \\
10 & GeoCFM & 4 & $2.81$ & $4.70$ \\
10 & GeoCFM & 8 & $2.96$ & $4.02$ \\
10 & UNet & --- & $5.51$ & $10.21$ \\
\midrule
20 & GeoCFM & 1 & $2.05$ & $5.11$ \\
20 & GeoCFM & 2 & $2.13$ & $5.13$ \\
20 & GeoCFM & 4 & $2.17$ & $4.70$ \\
20 & GeoCFM & 8 & $2.22$ & $4.02$ \\
20 & UNet & --- & $3.44$ & $10.21$ \\
\midrule
40 & GeoCFM & 1 & $1.56$ & $5.11$ \\
40 & GeoCFM & 2 & $1.61$ & $5.13$ \\
40 & GeoCFM & 4 & $1.62$ & $4.70$ \\
40 & GeoCFM & 8 & $1.64$ & $4.02$ \\
40 & UNet & --- & $2.08$ & $10.21$ \\
\bottomrule
\end{tabular}
\end{table}

\begin{table}[htb]
\centering
\caption{Enrichment metrics for the structural knowledge completion problem. See the note in Table~\ref{tab:enrichment_mineral} for interpretation of the results.}
\label{tab:enrichment_structure}
\begin{tabular}{lrrll}
\toprule
Top\,\% & Method & BW\,(px) & $E_\text{points}$ & $E_{\text{density}}$ \\
\midrule
5  & GeoCFM & 1   & $2.88$ & $1.91$ \\
5  & GeoCFM & 2   & $2.92$ & $2.17$ \\
5  & GeoCFM & 4   & $3.03$ & $2.60$ \\
5  & GeoCFM & 8   & $3.02$ & $2.52$ \\
5  & UNet   & --- & $4.65$ & $2.93$ \\
\midrule
10 & GeoCFM & 1   & $2.41$ & $1.91$ \\
10 & GeoCFM & 2   & $2.44$ & $2.17$ \\
10 & GeoCFM & 4   & $2.51$ & $2.60$ \\
10 & GeoCFM & 8   & $2.60$ & $2.52$ \\
10 & UNet   & --- & $3.20$ & $2.93$ \\
\midrule
20 & GeoCFM & 1   & $1.99$ & $1.91$ \\
20 & GeoCFM & 2   & $2.03$ & $2.17$ \\
20 & GeoCFM & 4   & $2.12$ & $2.60$ \\
20 & GeoCFM & 8   & $2.14$ & $2.52$ \\
20 & UNet   & --- & $2.42$ & $2.93$ \\
\midrule
40 & GeoCFM & 1   & $1.71$ & $1.91$ \\
40 & GeoCFM & 2   & $1.72$ & $2.17$ \\
40 & GeoCFM & 4   & $1.74$ & $2.60$ \\
40 & GeoCFM & 8   & $1.74$ & $2.52$ \\
40 & UNet   & --- & $1.90$ & $2.93$ \\
\bottomrule
\end{tabular}
\end{table}

\section{Conclusion and Outlook}

Building on the recently introduced tools for geospatial flow-matching, we discuss and extend positive-only discovery conditioned on multi-modal geoscience data. We investigate its extension from mineral-occurrence sampling to continental-scale mineral discovery and geological structure knowledge completion. Classifiers trained with pseudo-negatives incorporate invalid assumptions about unlabeled locations; this differs from fitting a conditional density to observed positive coordinates.

GeoCFM treats geospatial targets as samples from an unknown, continuous, multi-modal spatial density $\pi(p|d)$. The experiments use a uniform source distribution within each geographic tile and exclude targets near its boundary, allowing GeoCFM to be trained from observed positive locations without constructing partially incorrect pseudo-negative labels. We analyze the equal-mass assumption in independently stitched tile predictions, illustrate an explicit weighting scheme, and introduce a shared scale-conditioned multiscale flow. In the hierarchical sampler, coarse-scale predictions determine how many new particles are initialized within each finer tile.

The Australian mineral and crustal-boundary results extend the empirical scope of GeoCFM and suggest that conditional positive-only sampling can support both mineral prospectivity and structural knowledge completion. By learning conditional spatial densities from multi-modal geophysical and geological observables, GeoCFM can generate candidate mineral targets and structural completions without treating unlabeled regions as confirmed negatives. At the same time, the resulting densities should be interpreted as model-based spatial hypotheses rather than calibrated probabilities of true geological occurrence. Future work should focus on modeling observation bias, calibrating uncertainty, incorporating exploration and mapping effort, and validating predicted high-density regions against newly acquired geological, geophysical, or drilling data.

\section*{Funding}
This work was partially supported by grant \#7100 from the Saudi Arabian Mining Company (Maaden) to King Abdullah University of Science and Technology (KAUST) and The University of British Columbia (UBC).

\section*{Data Availability}
The raw public geoscientific datasets used in this study are available from Geoscience Australia and associated public web services. The Major Crustal Boundaries of Australia (2D) -- 2024 Edition dataset is available from Geoscience Australia under DOI \href{https://doi.org/10.26186/149663}{10.26186/149663} \citep{DoublierKorsch2024}. Mineral occurrence data were obtained from the Australian Mineral Occurrences Collection and the Mineral Occurrences -- State and Territory Survey Data web feature service \citep{GeoscienceAustralia2011MineralOccurrencesCollection,AuScope2026MineralOccurrences}. The geophysical, geochemical, radiometric, topographical, and conductivity conditioning layers were accessed through the Geoscience Australia Portal and associated Geoscience Australia web services. The U.S. example uses a gold and copper occurrence dataset (MRDS/MAS--MILS) from \citet{usgs_mrds} and data cubes were created from the USGS Earth Mapping Resources Initiative (Earth MRI) data \citep{usgs_earthmri}. Processed conditioning data cubes used in the experiments can be regenerated from the public source data using the preprocessing scripts provided with the code release.

\bibliographystyle{plainnat}
\bibliography{reference,pu}

\end{document}